\documentclass[namedreferences,hyperref,optionalrh,solaromanenum]{spr-sola}
\usepackage[T1]{fontenc}
\usepackage{lmodern}
\ifpdf\pdfmapfile{+marvosym.map}\fi
\makeatletter
\renewcommand{\@doi}{}
\renewcommand{\@copyright}{}
\renewcommand{\idline}{\hfill\thepage}
\makeatother
\usepackage{amsmath,amssymb}
\usepackage{graphicx}
\usepackage{booktabs}
\setcitestyle{aysep={},semicolon}

\newcommand{\kM}{K_M}
\newcommand{\kI}{K_I}
\newcommand{\sQS}{\sigma_{\rm qs}}
\newcommand{\solphys}{\textit{Sol. Phys.}}
\newcommand{\apj}{\textit{Astrophys. J.}}
\newcommand{\apjs}{\textit{Astrophys. J. Suppl. Ser.}}
\newcommand{\aap}{\textit{Astron. Astrophys.}}
\newcommand{\aj}{\textit{Astron. J.}}
\newcommand{\jastp}{\textit{J. Atmos. Sol.-Terr. Phys.}}
\newcommand{\pasp}{\textit{Publ. Astron. Soc. Pac.}}

\begin{document}
\begin{frontmatter}
\title{Non-Gaussian Statistics of Photospheric Images and Magnetograms of Active Regions}
\author[addressref={pulkovo},corref,email={korolkova@gaoran.ru}]{\inits{O.A.}\fnm{O.~A.~}\snm{Korolkova}\orcid{0000-0003-2324-9274}}
\author[addressref={newcastle}]{\inits{I.N.}\fnm{I.~N.~}\snm{Makarenko}}
\author[addressref={pulkovo,transport}]{\inits{D.M.}\fnm{D.~M.~}\snm{Volobuev}}
\author[addressref={pulkovo}]{\inits{N.G.}\fnm{N.~G.~}\snm{Makarenko}}
\runningauthor{O.A. Korolkova et al.}
\runningtitle{Non-Gaussian Statistics of Active Regions}
\address[id={pulkovo}]{Central Astronomical Observatory at Pulkovo of the Russian Academy of Sciences, Saint Petersburg, Russia}
\address[id={newcastle}]{Newcastle University, Newcastle upon Tyne, UK}
\address[id={transport}]{Emperor Alexander I St. Petersburg State Transport University, Saint Petersburg, Russia}

\begin{abstract}
Sunspot area and magnetic flux are usually estimated using a photometric boundary or a magnetic-field threshold, and the field within the selected region is characterized by its mean and variance. We test how fully these moments describe the field structure by analyzing spatial increments of continuum intensity and line-of-sight magnetic field in 26 active regions observed by the \textit{Helioseismic and Magnetic Imager} aboard the \textit{Solar Dynamics Observatory}. We apply a logarithmic transformation scaled to the quiet-Sun noise level of each frame and measure non-Gaussianity by the kurtosis, the standardized fourth central moment. Active-region increment distributions have sharp peaks and heavy tails, with kurtosis $\kM=7.2$\,--\,$20.6$ for magnetic field and $\kI=12.0$\,--\,$16.7$ for intensity. Quiet-Sun values are close to the Gaussian value of 3. Intensity kurtosis reflects the geometry of the umbra, penumbra, and surrounding photosphere and shows no significant difference between simple and complex groups in our sample. Magnetic-field kurtosis increases with polarity mixing and decreases with increment step $\ell$. Over $\ell=1.5$\,--\,$6''$, this decrease is well approximated by a power law $\kM\propto\ell^{-\gamma}$ with median $\gamma=0.35\pm0.02$, consistent with intermittency of the transformed field over this limited range. Across the 26 regions, the largest $1\%$ of increments by absolute magnitude account for a median of $72\%$ of the fourth moment for the magnetic field and $77\%$ for intensity.
\end{abstract}

\end{frontmatter}

\section{Introduction}
Sunspots are the most persistent and readily observed manifestations of the magnetic field in the solar photosphere, and for several centuries they have remained the main indicator of solar activity \citep{Vitinsky1986,Vaquero2007}. Sunspot-number indices were naturally complemented by physical parameters of active regions, primarily area and magnetic flux. Empirical relations between sunspot area and magnetic field strength have been known since early observations \citep{Nicholson1933,Houtgast1948} and have been widely used to reconstruct solar cyclicity on long time scales \citep{Nagovitsyn2006,Pevtsov2021,Virtanen2022}.

Regular space-borne observations at multiple wavelengths have fundamentally changed the available data. SOHO/MDI began observing in 1996 and SDO/HMI in 2010 \citep{Scherrer1995,Schou2012}. Instead of scalar indices for a group or a spot, modern instruments provide photospheric images and magnetograms in which the measured quantities are given as discrete fields sampled on a spatial grid. This has made it possible to use parameters based on local characteristics in forecasting systems, for example SHARP \citep{LekaBarnes2007,Bobra2014} or HED \citep{LiT2024,LiX2024}, and at the same time has sharpened an old question: what should be meant by ``the magnetic field of a spot'' expressed as a single number, and how should the integration area be defined when the flux is computed? Attempts to use the relation between photometric and magnetic structures for this purpose are usually based on comparing isophotes with contours of constant field strength (isogauss contours) \citep{Obridko2023,Schmassmann2026}; however, the result of such a comparison depends on the chosen level, on the evolutionary stage of the spot, and on the instrument \citep{Liu2012,Pevtsov2021}.

The validity of any threshold-based or averaged estimate depends on how completely the first two moments, the mean and the variance, characterize the spatially inhomogeneous structure of the field. For high-resolution images of natural scenes it is well known that the distributions of local intensity differences (increments) deviate markedly from the normal distribution: they have a pronounced central peak and heavy, slowly decaying tails \citep{Huang2000,LeePedersenMumford2003,MumfordDesolneux2010}. This shape reflects a combination of a large number of weak local variations and relatively rare sharp jumps corresponding to object boundaries, and it is quantified by high values of the kurtosis (the normalized fourth moment). \citet{Turiel1998} pointed out an analogy between these properties and the self-similarity of fully developed turbulent flows, for which the heavy tails of increment distributions are a statistical signature of power-law scaling \citep{Zeldovich1987,Frisch1995}.

Modern photospheric images and magnetograms are also high-resolution images, but the physical nature of their texture is different: the continuum intensity is shaped by convective flows and radiative transfer, whereas a magnetogram reflects a distribution formed by the interaction of the magnetic field with the plasma. Therefore it is not obvious that the regularities established for natural images carry over to solar data. For active-region magnetograms, intermittency has been studied with structure functions and their combinations, the flatness and hyperflatness functions, using SOHO/MDI and SDO/HMI data \citep{Abramenko2005,AbramenkoYurchyshyn2010,Abramenko2025}; one of the motivations was a possible relation between the intermittency index at small scales and the flare productivity of the region \citep{AbramenkoYurchyshyn2010}.

In this article we study the statistical properties of the intensity and the line-of-sight magnetic field in active regions using SDO/HMI, SOHO/MDI, and \textit{Hinode}/\allowbreak SOT-SP data. Our main goals are to quantify, by means of the kurtosis, how far the distributions of spatial increments deviate from the normal distribution, to find out which properties of active regions (ARs) this deviation depends on, and to assess how robust the results are with respect to the choice of spatial scale and instrument.

The article is organized as follows. Section~\ref{sec:data} describes the data, and Section~\ref{sec:method} the method. Results for the HMI sample and the comparison of three instruments are presented in Section~\ref{sec:results}. Section~\ref{sec:discussion} discusses the nature of the obtained distributions and possible implications for estimates of area and flux, the dependence of the kurtosis on the increment step, and the relation between the magnetic-field kurtosis and intermittency. The choice of normalization is justified in Appendix~\ref{app:norm}, and the relation of the magnetic-field kurtosis to the complexity and size of the region of interest (ROI) is examined in Appendix~\ref{app:minor}.

\section{Data}
\label{sec:data}

\subsection{SDO/HMI Sample}

We used full-disk line-of-sight magnetograms \texttt{hmi.M\_720s} and continuum images \texttt{hmi.Ic\_720s} \citep{Schou2012} with a spatial sampling of $0.504''$ per pixel. For each of 26 active regions observed in 2010\,--\,2020, a single observation time near the central meridian was selected: the central-meridian distance of the group center did not exceed $9.4^\circ$, and the latitude ranged from $-23^\circ$ to $+31^\circ$, so that the cosine of the heliocentric angle was $\mu\geq0.86$. The regions are listed in Table~\ref{tab:sample}. According to the Hale classification, 19 groups are simple (classes $\alpha$ and $\beta$) and 7 are complex (classes $\beta\gamma$ and $\beta\gamma\delta$). The group areas from the NOAA reports range from 60 to 1415 millionths of the solar hemisphere (MSH). The coordinates of the active-region center on the full disk (from SHARP data, \citealp{Bobra2014}) were used only as a starting point for locating the group; the ROI was determined from the continuum image (Section~\ref{sec:roi}).

\subsection{Active Region NOAA~11092 Observed by Three Instruments}

To compare instruments of different resolution, we selected active region NOAA~11092, observed near the central meridian on 3 August 2010. For this purpose we used a separate set of observations closest in time to the \textit{Hinode}/\allowbreak SOT-SP scan \citep{Tsuneta2008,Lites2013} (15:00\,--\,15:25~UT, sampling $0.297''\times0.320''$, MERLIN inversion, \citealp{Lites2007}): the SOHO/MDI magnetogram from the 96-minute-cadence series (15:59~UT, $1.986''$~pixel$^{-1}$) and continuum image (09:35~UT), and the 12-minute SDO/HMI data (15:11~UT).

The SOT map was resampled to a square $0.30''$ grid; we used the continuum and the line-of-sight field component $fB\cos\theta$, where $f$ is the filling factor. Regions of the same physical size, $108''\times108''$, centered on the intensity minimum of the sunspot umbra, were extracted from all three data sets. The difference in observation times (up to 6~hours for the MDI continuum) is due solely to data availability; since the region center in each data set was determined from the umbra, the displacement of the spot due to rotation does not affect the result.

\begin{table}[tbp]
\caption{The SDO/HMI sample and results. Times are $T_{\rm REC}$ converted to UT and rounded to the nearest minute. The Hale class is from the NOAA reports; coordinates refer to the group center; ROI is the size of the region of interest in pixels; $\kM$ and $\kI$ are the kurtosis of the magnetic-field and intensity increments ($\ell=1$~pixel); the value after $\pm$ is the standard deviation of the bootstrap estimates (Section~\ref{sec:incr}); $\alpha_M$ and $\alpha_I$ are the shape parameters of the generalized Gaussian distribution.}
\label{tab:sample}
\centering\footnotesize
\setlength{\tabcolsep}{2pt}
\begin{tabular}{rlllcrrrrr}
\toprule
NOAA & Date & Time (UT) & Hale & Coord. & ROI & $\kM$ & $\kI$ & $\alpha_M$ & $\alpha_I$\\
\midrule
11084 & 2010 Jul. 2 & 11:23 & $\alpha$ & S19\,E00 & $99\times100$ & $10.9\pm1.2$ & $14.1\pm1.3$ & 0.78 & 0.87 \\
11092 & 2010 Aug. 3 & 06:23 & $\beta$ & N13\,E03 & $176\times132$ & $9.5\pm0.6$ & $14.3\pm1.2$ & 0.90 & 0.92 \\
11127 & 2010 Nov. 22 & 12:35 & $\alpha$ & N24\,W01 & $106\times131$ & $7.3\pm0.9$ & $16.5\pm2.5$ & 1.11 & 0.95 \\
11131 & 2010 Dec. 8 & 09:11 & $\beta$ & N31\,W01 & $218\times156$ & $15.7\pm1.2$ & $14.6\pm1.2$ & 0.70 & 0.94 \\
11133 & 2010 Dec. 10 & 14:47 & $\alpha$ & N14\,W02 & $157\times142$ & $7.2\pm0.6$ & $16.7\pm1.8$ & 1.13 & 1.03 \\
11263 & 2011 Aug. 3 & 15:47 & $\beta\gamma\delta$ & N18\,W00 & $388\times204$ & $16.0\pm1.8$ & $12.0\pm0.6$ & 0.90 & 0.95 \\
11289 & 2011 Sep. 13 & 02:35 & $\beta$ & N24\,W02 & $211\times182$ & $13.0\pm1.1$ & $14.8\pm1.0$ & 0.80 & 0.88 \\
11302 & 2011 Sep. 28 & 17:35 & $\beta\gamma\delta$ & N12\,W04 & $426\times302$ & $20.6\pm3.0$ & $16.4\pm1.0$ & 1.02 & 0.98 \\
11312 & 2011 Oct. 10 & 05:59 & $\alpha$ & N23\,E07 & $146\times147$ & $9.2\pm0.6$ & $12.9\pm1.0$ & 0.75 & 0.93 \\
11366 & 2011 Dec. 8 & 21:47 & $\beta$ & N18\,E00 & $84\times76$ & $7.2\pm0.7$ & $12.3\pm1.8$ & 0.96 & 0.90 \\
11543 & 2012 Aug. 13 & 23:23 & $\beta\gamma$ & N22\,W07 & $204\times159$ & $15.0\pm1.3$ & $14.5\pm1.0$ & 0.82 & 0.88 \\
11621 & 2012 Nov. 30 & 19:23 & $\alpha$ & N15\,E00 & $149\times131$ & $7.3\pm0.5$ & $13.7\pm1.7$ & 1.05 & 0.98 \\
11692 & 2013 Mar. 15 & 22:35 & $\alpha$ & N09\,W03 & $156\times134$ & $12.1\pm1.7$ & $13.1\pm0.9$ & 0.76 & 0.93 \\
11903 & 2013 Nov. 23 & 19:35 & $\alpha$ & S11\,W01 & $116\times110$ & $10.4\pm1.1$ & $12.9\pm1.3$ & 0.84 & 0.93 \\
11921 & 2013 Dec. 15 & 20:47 & $\beta$ & N06\,W01 & $269\times185$ & $8.8\pm0.6$ & $15.3\pm1.0$ & 1.04 & 0.93 \\
11946 & 2014 Jan. 7 & 17:35 & $\beta\gamma$ & N09\,E01 & $377\times227$ & $13.0\pm1.1$ & $14.0\pm0.7$ & 1.04 & 0.99 \\
11944 & 2014 Jan. 7 & 22:23 & $\beta\gamma\delta$ & S10\,W01 & $734\times477$ & $13.0\pm0.8$ & $15.2\pm0.7$ & 1.11 & 1.04 \\
12218 & 2014 Nov. 30 & 04:35 & $\alpha$ & N17\,E01 & $130\times119$ & $9.5\pm0.7$ & $14.8\pm1.3$ & 0.82 & 0.89 \\
12645 & 2017 Apr. 1 & 03:23 & $\beta\gamma$ & S10\,W00 & $512\times194$ & $15.8\pm1.4$ & $12.6\pm0.6$ & 0.97 & 0.95 \\
12674 & 2017 Sep. 4 & 21:23 & $\beta$ & N13\,W01 & $676\times407$ & $11.8\pm0.6$ & $15.5\pm0.8$ & 1.09 & 1.15 \\
12767 & 2020 Jul. 27 & 14:11 & $\alpha$ & S20\,W01 & $86\times80$ & $12.7\pm1.6$ & $13.8\pm1.8$ & 0.67 & 0.85 \\
12776 & 2020 Oct. 20 & 00:23 & $\beta$ & S14\,W03 & $110\times80$ & $8.1\pm0.9$ & $14.6\pm1.9$ & 0.96 & 0.86 \\
12781 & 2020 Nov. 9 & 08:59 & $\beta$ & S23\,W01 & $400\times191$ & $13.2\pm1.9$ & $14.5\pm1.0$ & 1.04 & 1.02 \\
12786 & 2020 Nov. 28 & 23:59 & $\beta\gamma$ & S16\,E09 & $279\times257$ & $16.8\pm0.9$ & $12.0\pm0.6$ & 0.72 & 0.98 \\
12790 & 2020 Dec. 6 & 23:23 & $\beta$ & S23\,W01 & $85\times80$ & $10.1\pm1.3$ & $12.7\pm1.7$ & 0.77 & 0.84 \\
12794 & 2020 Dec. 27 & 09:47 & $\alpha$ & S16\,W03 & $139\times134$ & $11.4\pm1.0$ & $12.9\pm0.9$ & 0.74 & 0.93 \\
\bottomrule
\end{tabular}
\end{table}

\section{Method}
\label{sec:method}

\subsection{Choice of the ROI}
\label{sec:roi}

We consider a discrete image as a scalar field $X(i,j)$, either the intensity $I_c$ or the line-of-sight magnetic field $B_{\rm los}$, defined on a bounded subset of the square lattice $\mathbb{Z}^2$.

\begin{figure}[tbp]
\centering
\includegraphics[width=\textwidth]{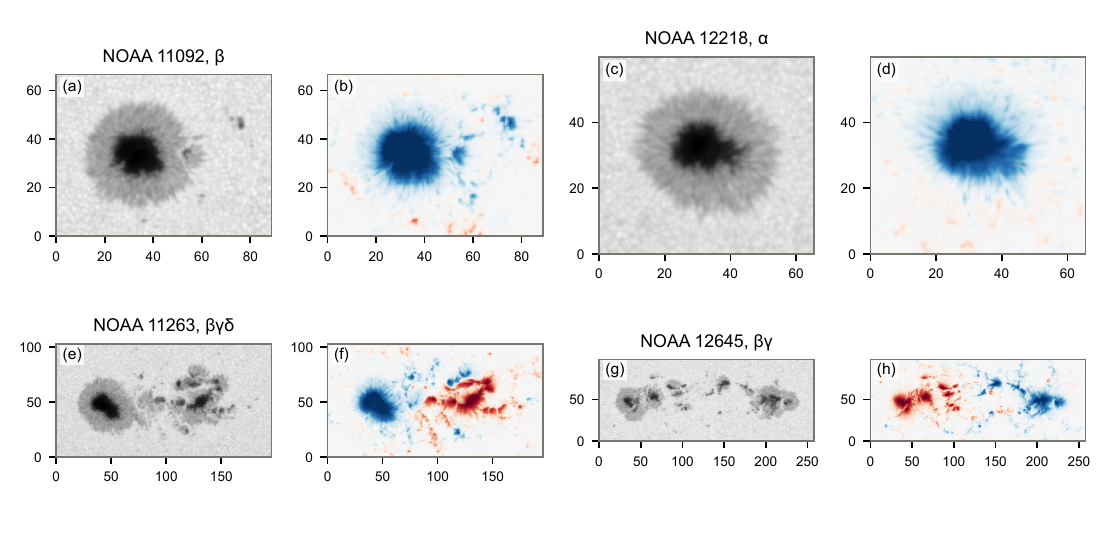}
\caption{Examples of ROIs. (a, c, e, g) Continuum images; (b, d, f, h) line-of-sight magnetograms (color scale $\pm1500$~G). Top: the simple groups NOAA~11092 and 12218; bottom: the complex groups NOAA~11263 and 12645. Axes are in arcseconds.}
\label{fig:montage}
\end{figure}

The ROI is a rectangular subfield containing the entire sunspot group together with the surrounding photosphere, within which the statistics are computed. By itself it is not a segmentation: all pixels of the ROI enter the computation on an equal footing, and whether a pixel belongs to a spot is never used. A simple continuum-intensity threshold suffices to locate the spots: $I_c\approx0.91\,I_{\rm loc}$, where $I_{\rm loc}$ is the median of $I_c$ in a $600''\times600''$ window around the group; spots were merged into a group by dilation with a reach of approximately $20''$ (40 HMI pixels), and the bounding rectangle of the group was extended by $0.5\,r_{\rm eq}$ on each side, where $r_{\rm eq}=\sqrt{A/\pi}$ and $A$ is the total area of the spots. For a single spot of radius $r$ this gives a square of side $3r$. The choice of threshold has practically no effect on the result: with a threshold of $0.9\,I_{\rm loc}$ the ROI boundaries shift by at most 4~pixels and the kurtosis changes by at most 3\,\%. The ROI sizes (Table~\ref{tab:sample}) range from $84\times76$ to $734\times477$ pixels; examples are shown in Figure~\ref{fig:montage}.

For each frame we also selected a $200\times200$-pixel quiet-Sun patch located near disk center, free of pores (the intensity of all pixels not lower than $0.85$ of the median), and having the minimum mean absolute magnetic field. From this patch we computed the robust standard deviations $\sigma_B$ and $\sigma_I$ ($1.4826$ times the median absolute deviation) and the quiet-Sun kurtosis used as a reference (the values are given in Section~\ref{sec:sample}).

\subsection{Data Transformation}

The distributions of intensity and magnetic field have a wide dynamic range, and the magnetic field, moreover, changes sign. Following \citet{MumfordDesolneux2010}, we consider increments of the logarithm of the quantity, but in a form applicable to both physical parameters of interest:
\begin{equation}
L(X)=\operatorname{sign}(X)\,\ln\!\left(1+\frac{|X|}{X_0}\right),\qquad X_0=k\,\sQS(X),\quad k=3,
\label{eq:L}
\end{equation}
where $\sQS(X)$ is the robust standard deviation of the same quantity in the quiet Sun of the same frame. For magnetograms $X_0=B_0=3\sigma_B$ (for HMI $\sigma_B=4.0$\,--\,$5.8$~G, i.e. $B_0\approx12$\,--\,$17$~G); for the intensity the sign is always positive and $X_0=I_0=3\sigma_I$ ($\sigma_I=2.8$\,--\,$3.3$\,\% of the quiet-Sun intensity $I_{\rm qs}$, $I_0\approx0.09\,I_{\rm qs}$).

The transformation in Equation~(\ref{eq:L}) is linear for $|X|\ll X_0$ and logarithmic for $|X|\gg X_0$; in essence, it is analogous to the $\operatorname{arcsinh}$ scale well known in astronomy \citep{Lupton1999}. Thus noise and background fluctuations (of order $\sQS$) remain in the nearly linear regime, while the logarithmic compression acts mainly on active structures. The threshold $X_0$ scales with the data, so the distribution of $L$ and all quantities derived from it are invariant under a linear recalibration $X\mapsto cX$. This is essential when comparing instruments whose calibrations differ by a factor of 1.3\,--\,1.4 \citep{Liu2012}. For the intensity at $I\gg I_0$ (photosphere, penumbra), $L\approx\ln I-\ln I_0$, and the increments of $L$ coincide with the increments of $\ln I$; the difference appears only in the dark umbra. The choice $k=3$ is justified in Appendix~\ref{app:norm}.

\subsection{Increments and Kurtosis}
\label{sec:incr}

Increments with a step $\ell$ (in pixels) were computed in four directions:
\begin{equation}
\begin{aligned}
\Delta_1 &= L(i,j+\ell)-L(i,j), & \Delta_2 &= L(i+\ell,j)-L(i,j),\\
\Delta_3 &= L(i+\ell,j+\ell)-L(i,j), & \Delta_4 &= L(i+\ell,j-\ell)-L(i,j).
\end{aligned}
\label{eq:incr}
\end{equation}
For the diagonal increments $\Delta_3$ and $\Delta_4$ the physical step length is larger by a factor of $\sqrt2$, so when averaging over directions, $\ell$ should be understood as the nominal step along the lattice axes. Where the values of $L$ in neighboring pixels are close, $\Delta$ is close to zero. This approach reduces the influence of the slowly varying background and emphasizes the statistical properties of local inhomogeneities.

For each direction we computed the kurtosis
\begin{equation}
K=\frac{m_4}{m_2^2}=\frac{\left\langle(\Delta-\langle\Delta\rangle)^4\right\rangle}{\left\langle(\Delta-\langle\Delta\rangle)^2\right\rangle^2},
\label{eq:kappa}
\end{equation}
where $m_2$ and $m_4$ are the second and fourth central moments, and $\langle\cdot\rangle$ denotes the average over the ROI pixels for the given direction. The final value of $K$ is the mean of the four values obtained for the different directions. For the normal distribution $K=3$; we use the classical definition rather than the excess kurtosis $K-3$. As a function of the step $\ell$, the quantity $K(\ell)=S_4(\ell)/S_2^2(\ell)$ is approximately equal to the flatness function built from the fourth- and second-order structure functions \citep{Frisch1995,Abramenko2005} (see Section~\ref{sec:scale} for details). The intensity kurtosis is denoted by $\kI$ and the magnetic-field kurtosis by $\kM$; unless stated otherwise, $\ell=1$~pixel. This standard step is used to compare regions observed with the same instrument. For comparisons between instruments, we use $K(\ell)$ with $\ell$ in arcseconds.

Since the increments of neighboring pixels are correlated, the uncertainty of $K$ was estimated with a block bootstrap \citep{Kunsch1989,EfronTibshirani1993}: the ROI was divided into $16\times16$-pixel blocks, from which a sample was drawn with replacement 200 times; at each repetition the block grid was shifted by a random offset, and incomplete edge blocks were used on an equal footing with complete ones, so that the entire ROI was covered. The uncertainty of $K$ was taken to be the standard deviation of the 200 bootstrap estimates. The median relative uncertainty is 9\,\% for $\kM$ and 7.5\,\% for $\kI$. Note that the estimate grows with the block size: for $32\times32$-pixel blocks it increases by a factor of 1.3\,--\,1.5 without saturating, because the ROI is statistically inhomogeneous. Therefore the quoted uncertainties should be regarded only as lower limits.

The magnetic-field kurtosis depends on direction. Along the lattice axes $\kM$ is higher than along the diagonals; however, this is mainly because the diagonal step is longer by a factor of $\sqrt2$, while $\kM$ decreases with step. The difference between the two axes exceeds the statistical uncertainty in some of the regions and is probably related to the preferred orientation of field structures, in particular of polarity inversion lines. Since the orientation of a region relative to the lattice is arbitrary, we use the average over the four directions and do not include the spread between them in the uncertainty; the anisotropy of the kurtosis will be analyzed separately. No systematic directional dependence was found for the intensity.

According to \citet{Huang2000}, \citet{LeePedersenMumford2003}, and \citet{MumfordDesolneux2010}, increment distributions of natural-scene images have a pronounced central peak and heavy tails (following K.~Pearson, such distributions with $K\gg3$ are called leptokurtic; \citealp{Shanmugam2015}), and they are well approximated by the generalized Gaussian distribution (GGD; in the natural-image literature it is also called the generalized Laplacian distribution):
\begin{equation}
p(x)=\frac{\alpha}{2s\,\Gamma(1/\alpha)}\exp\!\left(-\left|\frac{x}{s}\right|^{\alpha}\right),
\label{eq:ggd}
\end{equation}
where $\alpha$ is the shape parameter and $s$ is the scale ($\alpha=2$ gives the normal distribution, $\alpha=1$ the Laplace distribution, and $\alpha<1$ corresponds to heavy tails).

For comparison, we fitted the increment distributions with the same model, Equation~(\ref{eq:ggd}). The shape parameter was estimated by maximum likelihood from the pooled sample of increments in the four directions; before pooling, the increments in each direction were normalized to zero mean and unit variance. A least-squares fit to the logarithm of the histogram depends on the binning: changing the binning rule changes $\alpha$ for the same region by 0.1\,--\,0.25.

The kurtosis of the GGD (Equation~(\ref{eq:ggd})) is uniquely determined by the shape parameter,
\begin{equation}
K_{\rm GGD}(\alpha)=\frac{\Gamma(5/\alpha)\,\Gamma(1/\alpha)}{\Gamma^2(3/\alpha)},
\label{eq:kggd}
\end{equation}
so the difference between $K_{\rm GGD}$ and the measured $K$ shows how well the GGD describes the tails of the observed distributions.

\section{Results}
\label{sec:results}

\subsection{Example: NOAA~11131}

\begin{figure}[t]
\centering
\includegraphics[width=\textwidth]{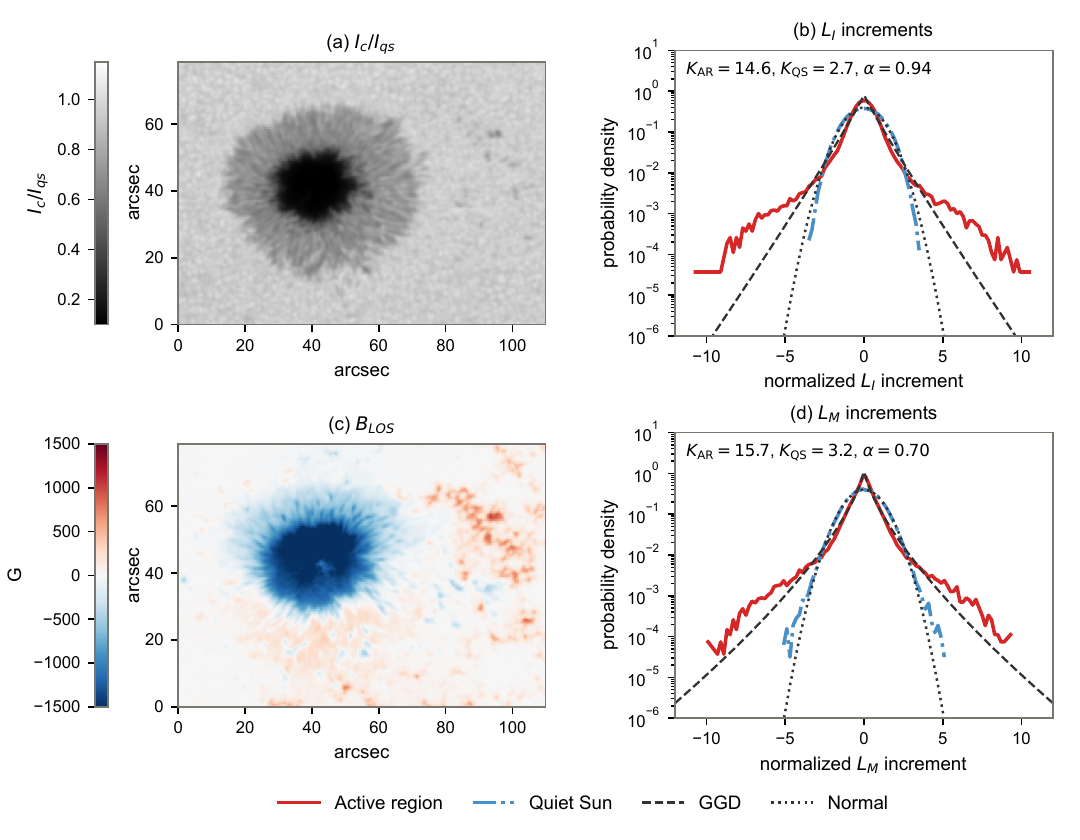}
\caption{Active region NOAA~11131 on 2010 December 8, 09:11~UT. (a) Continuum image normalized to the quiet-Sun intensity; (c) line-of-sight magnetogram; (b, d) probability densities of the increments of $L_I$ and $L_M$ ($\ell=1$~pixel), normalized to unit variance, for the active region and for the quiet Sun of the same frame. The dashed curve is the generalized Gaussian distribution (Equation~(\ref{eq:ggd})), and the dotted curve is the normal distribution.}
\label{fig:example}
\end{figure}

Figure~\ref{fig:example} shows the continuum image and magnetogram of active region NOAA~11131, which is dominated by a single spot, together with the distributions of normalized increments. The distributions have a sharp peak and heavy tails extending to 8\,--\,10 standard deviations: $\kI=14.6$ and $\kM=15.7$. The kurtosis values for the quiet Sun of the same frame are close to Gaussian ($\kI=2.7$, $\kM=3.2$). The GGD with the fitted parameters ($\alpha_I=0.94$, $\alpha_M=0.70$) describes the core of the distributions well but underestimates the tails by one to two orders of magnitude.

\subsection{Increment Statistics in the SDO/HMI Sample}
\label{sec:sample}

The results for all 26 regions are listed in Table~\ref{tab:sample}. In all cases the increment distributions are leptokurtic: $\kM=7.2$\,--\,$20.6$ (median 11.6) and $\kI=12.0$\,--\,$16.7$ (median 14.2). For the quiet-Sun patches of the same frames $\kM=3.2$\,--\,$4.1$ (median 3.3) and $\kI=2.64$\,--\,$2.70$. Thus, at the scale of one HMI pixel the quiet photosphere and the quiet magnetic network are statistically close to Gaussian, and the entire kurtosis excess comes from the active region: the ratio of $\kM$ in the active region to $\kM$ in the quiet Sun ranges from 2.1 to 6.1. The kurtosis of the quiet-Sun intensity increments is slightly below the Gaussian value, which may be related to the quasi-regular cellular pattern of granulation.

The fourth moment is dominated by a small fraction of increments: the 1\,\% of increments with the largest absolute values account for about three quarters of it (median 72\,\% for the magnetic field and 77\,\% for the intensity). For comparison, the same selection would give only one quarter for the normal distribution.

The GGD shape parameter (Equation~(\ref{eq:ggd})) ranges over $\alpha_M=0.67$\,--\,$1.13$ and $\alpha_I=0.84$\,--\,$1.15$. For the magnetic field $\alpha<1$ in 65\,\% of the cases, and for the continuum in 85\,\%. The median kurtosis predicted by Equation~(\ref{eq:kggd}) for the fitted $\alpha$ is 7.1 and 6.7, respectively, which is a factor of 1.6 and 2.1 lower than the median of the measured values. Consequently, the GGD, which we use following \citet{MumfordDesolneux2010}, describes the shape of the distribution core but not the weight of the tails, and the value of $\alpha$ alone is not a reliable measure of non-Gaussianity. A least-squares fit to the logarithm of the histogram gives smaller values of $\alpha$ and reproduces the tails better, but describes the central peak worse.

\subsection{Comparison of Instruments: NOAA~11092}
\label{sec:3instr}

\begin{figure}[t]
\centering
\includegraphics[width=\textwidth]{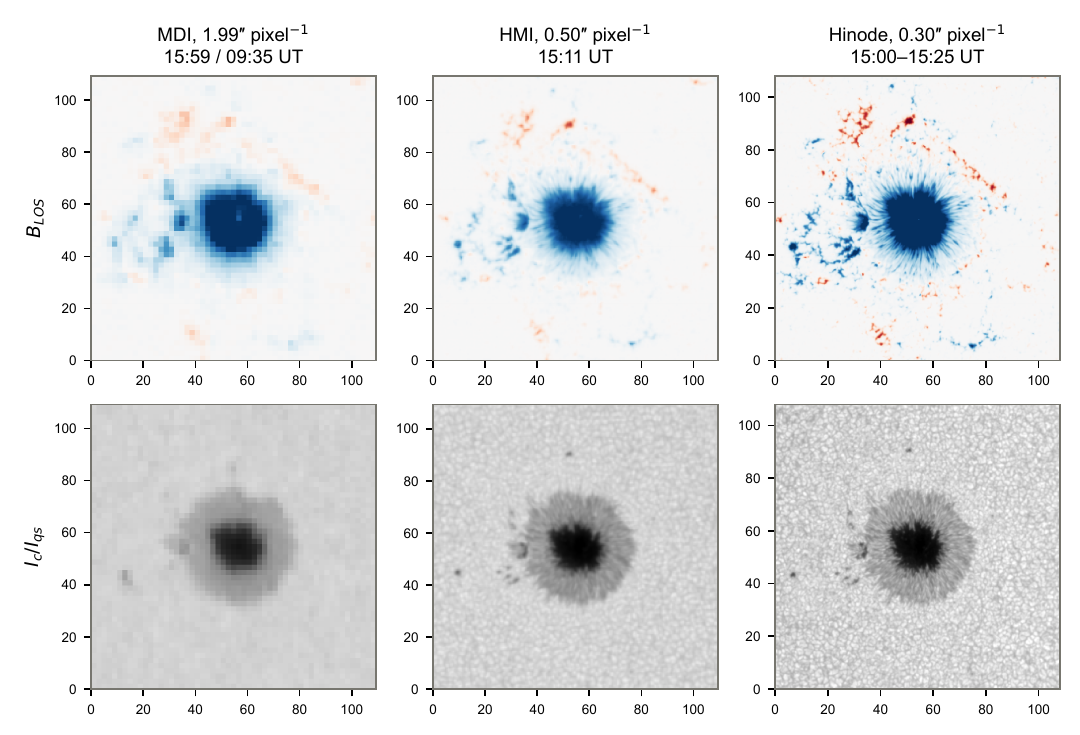}
\caption{Active region NOAA~11092 on 2010 August 3. Top row: line-of-sight magnetograms (scale $\pm1500$~G); bottom row: continuum images; from left to right: SOHO/MDI, SDO/HMI, and \textit{Hinode}/\allowbreak SOT-SP. The field of view is $108''\times108''$; axes are in arcseconds.}
\label{fig:3img}
\end{figure}

\begin{figure}[t]
\centering
\includegraphics[width=\textwidth]{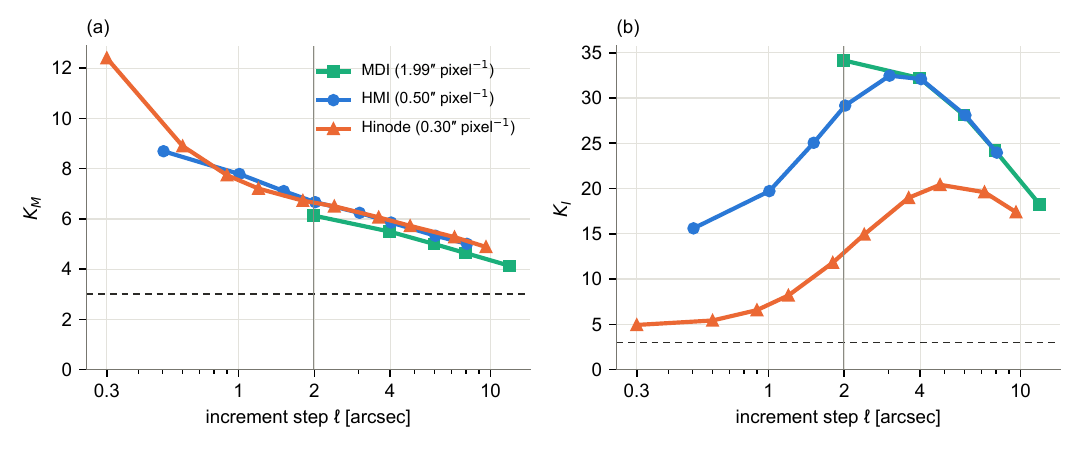}
\caption{Active region NOAA~11092: kurtosis of the magnetic field (a) and of the intensity (b) as a function of the increment step in arcseconds for the three instruments; the abscissa is logarithmic. The vertical line marks the MDI pixel size, and the dashed line marks $K=3$ (normal distribution).}
\label{fig:3instr}
\end{figure}

Images of NOAA~11092 from the three instruments are shown in Figure~\ref{fig:3img}, and the results are given in Table~\ref{tab:3instr} and Figure~\ref{fig:3instr}. The normalization in Equation~(\ref{eq:L}) was performed for each instrument using its own quiet Sun. The SOT field of view ($\approx115''$) contains no quiet-Sun patch, so $\sigma_B$ and $\sigma_I$ were estimated from pixels far from the spot.

\begin{table}[t]
\caption{NOAA~11092: quiet-Sun noise $\sigma_B$ and contrast $\sigma_I/I_{\rm qs}$, and the increment kurtosis at a step of one pixel and at $\ell\approx2''$ (1, 4, and 7 pixels for MDI, HMI, and \textit{Hinode}, respectively). Uncertainties ($\pm$) are standard deviations of the bootstrap estimates and are reported only for the one-pixel step.}
\label{tab:3instr}
\centering\footnotesize
\setlength{\tabcolsep}{3.5pt}
\begin{tabular}{@{}lccccccc@{}}
\toprule
Instrument & Pixel & $\sigma_B$ [G] & $\sigma_I/I_{\rm qs}$ & $\kM$, 1 pix. & $\kM$, $2''$ & $\kI$, 1 pix. & $\kI$, $2''$\\
\midrule
SOHO/MDI & $1.99''$ & 9.7 & 1.3\,\% & $6.1\pm0.4$ & 6.1 & $34.2\pm7.0$ & 34.2 \\
SDO/HMI & $0.50''$ & 5.3 & 3.1\,\% & $8.7\pm0.6$ & 6.7 & $15.6\pm2.2$ & 29.2 \\
\textit{Hinode}/\allowbreak SOT-SP & $0.30''$ & 8.8 & 6.8\,\% & $12.4\pm0.9$ & 6.6 & $4.9\pm0.6$ & 13.5 \\
\bottomrule
\end{tabular}
\end{table}

At a step of one pixel, $\kM$ increases with resolution (Table~\ref{tab:3instr}); however, when the step is expressed in arcseconds, the $\kM(\ell)$ curves of the three instruments are close (Figure~\ref{fig:3instr}a): at $\ell\approx2''$, $\kM=6.1$, 6.7, and 6.6 for MDI, HMI, and \textit{Hinode}, respectively. The curves for the simultaneous HMI and \textit{Hinode} data practically coincide for $\ell\geq1''$, and the MDI values are only slightly lower. Hence the difference in $\kM$ on the native grids of the instruments is explained mainly by the different physical scale of a one-pixel increment. Since the \textit{Hinode} field is derived from a different spectral line and with a different inversion, the agreement of the curves for one region does not exclude differences for other regions.

For the intensity, MDI and HMI agree for $\ell\geq4''$ ($\kI=32$ at $4''$ for both). At such steps an increment spans several granules, and the contribution of granulation in both data sets reduces to a weak, nearly Gaussian background against which the same large jumps at the edges of the umbra and penumbra stand out. The \textit{Hinode} $\kI$ values are noticeably lower ($\kI\approx20$ at $4''$; Figure~\ref{fig:3instr}b). The \textit{Hinode} continuum is observed at a different wavelength, and its granulation contrast is about twice as high: the background is stronger, so the relative weight of rare large jumps, and with it the kurtosis, decreases.

\section{Discussion}
\label{sec:discussion}

\subsection{Two Kinds of Non-Gaussianity}
\label{sec:nature}

What $I_c$ and $B_{\rm los}$ have in common is that the kurtosis is determined by a few sharp jumps: in the continuum image, by the boundaries between umbra, penumbra, and photosphere; in the magnetogram, by locations of large field variation. This also explains the sensitivity of $K$ to local artifacts and the relatively large statistical uncertainty of the estimate. However, the origin of these jumps, and hence the nature of the high kurtosis, is different for the intensity and for the magnetic field.

We characterize these relationships using Spearman's rank correlation coefficient $\rho$, which does not assume linearity and is robust to outliers; statistical significance is assessed by $p$-values under the null hypothesis of no association.

We find no significant dependence of the intensity kurtosis on the magnetic complexity of the group (medians 14.3 for simple and 14.0 for complex ARs) and no significant correlation with $\kM$. The distribution of intensity increments in the ROI is formed by numerous weak, nearly Gaussian granulation fluctuations and rare large jumps at the edges of the umbra and penumbra. Therefore $\kI$ is determined mainly by the fraction of pixels at these edges, which is confirmed by the negative correlation between $\kI$ and the fraction of the ROI area occupied by spots ($\rho=-0.47$, $p=0.01$). For the 19 simple groups, in square ROIs with sides from $3r$ to $5r$, the median $\kI$ increases from 12.6 to 16.3. The dependence of $\kI$ on the step is non-monotonic: the median increases from 14.2 at $\ell=1$ to 17.4 at $\ell=4$~pixels and decreases to 12.9 at 16~pixels, and the position of the maximum grows with ROI size and is not a universal scale. The same mechanism explains the differences between the instruments in intensity for NOAA~11092 (Section~\ref{sec:3instr}). Thus $\kI$ characterizes the geometry of the spot edge within the selected region, and its numerical values are meaningful only together with the rule used to select the ROI.

\begin{figure}[t]
\centering
\includegraphics[width=\textwidth]{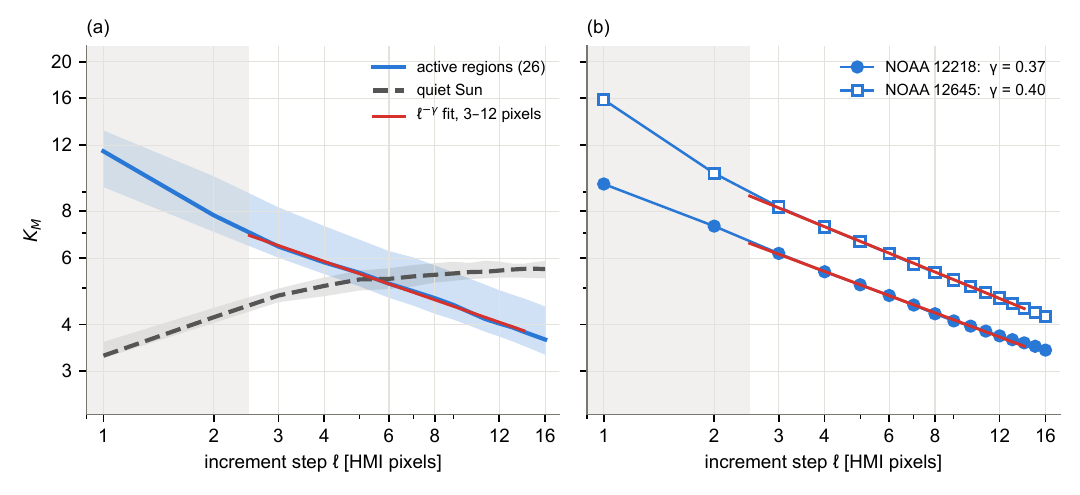}
\caption{Magnetic-field increment kurtosis $\kM$ versus step $\ell$ on
log--log axes. (a) Medians and interquartile ranges for 26 active regions (solid) and their quiet-Sun patches (dashed). (b) NOAA~12218 (circles) and NOAA~12645 (squares). Red lines show power-law fits over $\ell=3$--$12$ HMI pixels. The gray band marks steps excluded from the fits.}
\label{fig:scaling}
\end{figure}

The magnetic-field kurtosis, by contrast, does depend on the magnetic complexity of the group: the median $\kM$ is 10.1 for simple and 15.8 for complex ARs, and the difference is significant ($p=6\times10^{-5}$, Mann\,--\,Whitney test). This is explained by the mixing of polarities: with the adopted normalization, an increment across a polarity inversion line contributes to $L_M$ an amount of order $2\ln(1+|B|/B_0)$, so $\kM$ is particularly sensitive to locations where fields of opposite sign are close together. Appendix~\ref{app:minor} quantifies the association with polarity mixing.

Unlike $\kI$, the magnetic-field kurtosis hardly depends on the choice of the frame around a given group: in the same square ROIs of simple groups, $\kM$ stays within 9.5\,--\,9.9. With increasing step, $\kM$ decreases monotonically in all 26 regions (Figure~\ref{fig:scaling}a): the median values are 11.6, 7.8, 5.9, 4.7, and 3.6 at $\ell=1$, 2, 4, 8, and 16~pixels ($0.5$\,--\,$8''$); at steps of up to three pixels neighboring HMI pixels are correlated because of the point-spread function, so the values at $\ell=1$ and 2 also reflect instrumental properties. For the quiet Sun, in contrast, $\kM$ increases with step (from 3.3 to 5.6): at a one-pixel step the increments are dominated by noise, whereas on scales of 3\,--\,8~pixels ($1$\,--\,$4''$) elements of the magnetic network emerge from the noise. Together with the agreement of the $\kM(\ell)$ curves of the three instruments for NOAA~11092, this indicates that $\kM$ characterizes the intrinsic structure of the field rather than the geometry of the selected region. Whether the scale dependence of $\kM$ can be regarded as a manifestation of field intermittency is discussed in Section~\ref{sec:scale}.

\subsection{Implications for Area and Flux Estimates}
\label{sec:flux}

A small fraction of the largest spatial increments accounts for most
of the fourth moment of both the magnetic-field and intensity increments. One may therefore expect that estimates of area and flux based on the first two moments in a region selected by a fixed field level or by the projection of the photometric boundary are sensitive both to the choice of contour and to the instrument resolution. For the intensity, moreover, the statistics are determined mainly by the geometry of the selected region. These considerations motivate non-threshold methods, in which the membership of a pixel in a structure is defined by taking local field homogeneity into account, and the parameters are determined from the data themselves. One such method, based on fuzzy measures and the Choquet integral \citep{Beliakov2020}, and the sensitivity of threshold-based estimates will be considered in a separate article.

In practical terms, the results imply that kurtosis values can be compared only at the same physical increment step and with the same ROI selection rule; the quantity that is comparable between instruments is the function $K(\ell)$ with the step in arcseconds, rather than the value at a one-pixel step.

\subsection{Scale Dependence of the Magnetic-Field Kurtosis and Intermittency}
\label{sec:scale}

As a function of the step, the kurtosis in Equation~(\ref{eq:kappa}) coincides with the flatness function used in turbulence theory and multifractal analysis \citep{ParisiFrisch1985,Frisch1995,Jaffard1997,Abramenko2005}. Here $X=L_M$ is the transformed field of Equation~(\ref{eq:L}) rather than the original $B_{\rm los}$; hence the exponent $\gamma$, like $K$, depends on the transformation parameter $k$  and characterizes $L_M$. For a field $X$ we define the increment at scale $\ell$ as $\Delta_\ell X(\mathbf{x})=X(\mathbf{x}+\boldsymbol{\ell})-X(\mathbf{x})$, $|\boldsymbol{\ell}|=\ell$ (as above, $\ell$ is the nominal step along the lattice axes). We denote the structure function of order $q$ by $S_q(\ell)=\langle|\Delta_\ell X|^q\rangle$ and the flatness by
\begin{equation}
K(\ell)=\frac{S_4(\ell)}{S_2^2(\ell)}=\frac{\langle(\Delta_\ell X)^4\rangle}{\langle(\Delta_\ell X)^2\rangle^2}.
\label{eq:flat}
\end{equation}
At any step $\ell$, Equations~(\ref{eq:kappa}) and~(\ref{eq:flat}) differ only in the subtraction of the mean increment in Equation~(\ref{eq:kappa}). In practice the mean increment within an ROI is negligible.

If a field is self-similar, the shape of the increment distribution does not change with scale: under $\ell\to\lambda\ell$ the distribution is only stretched. For self-similar natural images, according to \citet{MumfordDesolneux2010}, the scaling is described by
\begin{equation}
p_{\Delta_{\lambda\ell}X}(x)=\frac{1}{\lambda^{H}}\,p_{\Delta_\ell X}\!\left(\frac{x}{\lambda^{H}}\right),
\label{eq:mumford}
\end{equation}
where $H$ is the Hurst exponent. Then $S_q(\ell)\propto\ell^{qH}$ and $K(\ell)=\mathrm{const}$ (recall that $K=3$ for Gaussian noise). For an intermittent (multifractal) field $S_q(\ell)\propto\ell^{\zeta(q)}$ with a nonlinear, concave function $\zeta(q)$, and
\begin{equation}
K(\ell)\propto\frac{\ell^{\zeta(4)}}{\left(\ell^{\zeta(2)}\right)^2}
=\ell^{-\gamma},\qquad \gamma=2\zeta(2)-\zeta(4)>0,
\label{eq:gamma}
\end{equation}
that is, as $\ell\to0$ the increment distribution becomes increasingly peaked: small-scale field jumps are rare but very strong. This is the definition of intermittency adopted here. In multifractal analysis, moments up to $q=6$ are commonly used (the hyperflatness $S_6/S_2^3$; \citealp{Abramenko2005,AbramenkoYurchyshyn2010,Abramenko2025}); however, at small scales the noise contribution to such moments grows as the sixth power of its amplitude, so we restrict ourselves to the fourth moment and the exponent $\gamma$.

A monotonic increase of $K$ with decreasing $\ell$ does not by itself prove intermittency: it is also produced by a field with isolated sharp jumps (the umbral edge, a polarity inversion line). A more stringent indicator is the power law of Equation~(\ref{eq:gamma}). For all 26 regions, $\kM$ was computed for steps $\ell=1,2,\dots,16$~pixels (Figure~\ref{fig:scaling}). On a log\,--\,log plot the dependences are close to straight lines over $\ell\approx3$\,--\,12~pixels ($1.5$\,--\,$6''$, about 1\,--\,4~Mm). A fit over this range gives a median $\gamma=0.35\pm0.02$ (the uncertainty is the standard deviation of the bootstrap estimates of the median over the 26 regions); the rms deviation of the points from the straight line in $\ln\kM$ does not exceed 4\,\% in any region. The estimate is robust to the choice of range: for ranges of 2\,--\,12, 3\,--\,10, 4\,--\,12, 3\,--\,16, and 4\,--\,16~pixels the median $\gamma$ is 0.34\,--\,0.37, a variation comparable to the bootstrap uncertainty. For $\ell<3$ the decrease is steeper, which is probably related to noise and the HMI point-spread function. For $\ell\gtrsim12$ the finite size of the ROI comes into play: for small regions the curves bend downward. The median curves of simple and complex groups differ in level but not in slope; the medians of the individual estimates of $\gamma$ are 0.33 and 0.39, and the difference is not significant ($p=0.23$).

Such behavior of the flatness function is characteristic of intermittent fields \citep{Zeldovich1987,Frisch1995}. The scaling range spans only a factor of four in $\ell$, which is too narrow to establish multifractality. A detailed analysis requires comparison with models, and we leave it for a separate study.

\section{Conclusions}

\begin{enumerate}
\item The distributions of spatial increments of the intensity and the line-of-sight field in active regions are leptokurtic: for 26 SDO/HMI regions $\kM=7.2$\,--\,$20.6$ and $\kI=12.0$\,--\,$16.7$, whereas the quiet Sun of the same frames is close to Gaussian ($\kM=3.2$\,--\,$4.1$, $\kI=2.64$\,--\,$2.70$). The 1\,\% of largest increments by absolute magnitude account for a median of 72\,\% (magnetic field) and 77\,\% (intensity) of the fourth moment.
\item The non-Gaussianity of the intensity is determined by the geometry of the umbra\,--\,penumbra\,--\,photosphere transition: $\kI$ shows no significant dependence on the magnetic complexity of the group, is related to the fraction of the ROI occupied by spots, and has a maximum at a step that grows with ROI size.
\item The non-Gaussianity of the magnetic field reflects its intrinsic structure: $\kM$ increases with the mixing of polarities (10.1 for simple and 15.8 for complex groups; the difference persists when the region size is taken into account) and decreases monotonically with scale in all regions.
\item For NOAA~11092 the $\kM(\ell)$ curves from SOHO/MDI, SDO/HMI, and \textit{Hinode}/\allowbreak SOT-SP agree when the step is expressed in arcseconds; the differences in the values at a one-pixel step mainly reflect the different physical scale of the increment.
\item At steps of $1.5$\,--\,$6''$ (about 1\,--\,4~Mm), the decrease of $\kM$ follows the power law $\kM\propto\ell^{-\gamma}$ with a median $\gamma=0.35\pm0.02$; the difference in the exponent between simple and complex groups is not significant. In the multifractal formalism this corresponds to $\gamma=2\zeta(2)-\zeta(4)>0$ and is consistent with intermittency of the transformed magnetic field over the narrow scaling range.
\end{enumerate}

\begin{acks}
SDO data are courtesy of NASA/SDO and the HMI science team. SOHO is a project of international cooperation between ESA and NASA. \textit{Hinode} is a Japanese mission developed and launched by ISAS/JAXA, with NAOJ as domestic partner and NASA and STFC (UK) as international partners. It is operated by these agencies in cooperation with ESA and NSC (Norway).
\end{acks}

\appendix
\section{Choice of Normalization}
\label{app:norm}

\begin{figure}[!htbp]
\centering
\includegraphics[width=0.84\textwidth]{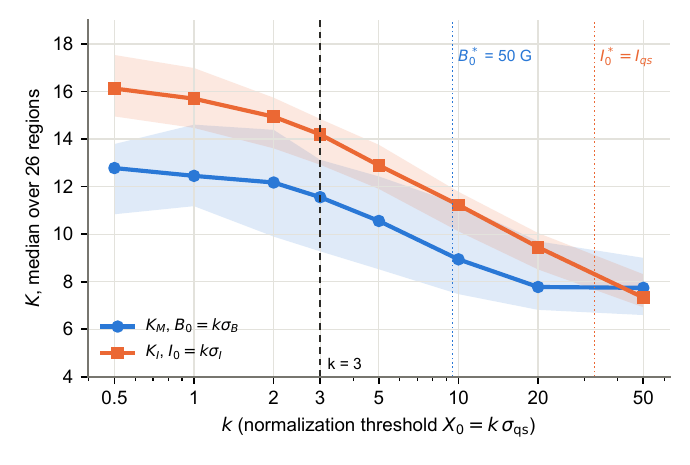}
\caption{Median (line) and interquartile range (shading) of the kurtosis over 26 active regions as a function of the threshold $X_0=k\,\sQS$ in Equation~(\ref{eq:L}). Vertical lines: dashed, the adopted value $k=3$; dotted, the alternative thresholds $B_0^*=50$~G ($k\approx9.5$) and $I_0^*=I_{\rm qs}$ ($k\approx33$).}
\label{fig:norm}
\end{figure}

The increment kurtosis is not invariant under nonlinear transformations of the data, so the choice of the threshold $X_0$ in Equation~(\ref{eq:L}) requires justification. Figure~\ref{fig:norm} shows the median kurtosis over the 26 regions as a function of $k=X_0/\sQS$. At small $k$, logarithmic compression extends to weaker signals, increasing the relative weight of fluctuations near zero. At large $k$, the transformation is approximately linear, and the kurtosis approaches that of the increments of the original data.

We characterize the sensitivity to the choice of $k$ by the relative change of the median kurtosis when $k$ is doubled (from the local slope of $\ln K$ versus $\log_2k$). For $k\leq2$ the dependence is weak: the change does not exceed 8\,\%. At $k=3$ it is about 11\,\%, and at $k\approx5$\,--\,10 it is 15\,--\,17\,\% for both quantities. The difference in $\kM$ between simple and complex groups is significant ($p<0.01$) for $1\leq k\leq50$ and is lost at $k=0.5$, when the noise near zero is amplified by the logarithm. The value $k=3$ lies at the edge of the weak-dependence range and has a clear meaning: everything that does not differ from the background at the $3\sQS$ level remains in the nearly linear regime of the transformation.

For comparison, Figure~\ref{fig:norm} marks two alternative thresholds that are not related to the frame noise: a fixed $B_0^*=50$~G (for HMI this corresponds to $k\approx9.5$, with a median $\kM=8.8$) and $I_0^*=I_{\rm qs}$ (corresponding to $k\approx33$). Both lie in the range of strong dependence on $k$, and a fixed threshold in gauss is, moreover, instrument-dependent.

\section{Polarity Mixing and ROI Size}
\label{app:minor}

As a quantitative measure of polarity mixing we use the flux fraction of the minority polarity in the ROI, $\min(\Phi_+,\Phi_-)/(\Phi_++\Phi_-)$, where $\Phi_+$ and $\Phi_-$ are the magnitudes of the total fluxes of the positive and negative polarities, respectively. $\kM$ correlates with the minority-polarity fraction ($\rho=0.87$, $p=7\times10^{-9}$). It increases rapidly at small fractions and then saturates.

Since complex groups are on average larger than simple ones, and $\kM$ also correlates with the ROI area, the difference between simple and complex groups might be explained simply by region size. We tested this in two ways. The partial correlation of $\kM$ at fixed ROI area remains significant both with the group type ($\rho=0.50$, $p=0.01$) and with the minority-polarity fraction ($\rho=0.77$, $p=6\times10^{-6}$). A regression of $\ln\kM$ on group type and the logarithm of the ROI area simultaneously shows that only the group type is significant: at the same area, $\kM$ of complex groups is about 1.4 times higher. Thus the difference cannot be reduced to region size. Since the sample contains only seven complex groups, these estimates should be regarded as preliminary: they are consistent with a decisive role of polarity mixing but do not prove it.

\begin{authorcontribution}
All authors contributed to the conception and design of the study, the interpretation of the results, and the revision of the manuscript. O.A.K. processed and analyzed the data and prepared the first draft. I.N.M. assisted with the analysis code. All authors read and approved the final manuscript.
\end{authorcontribution}

\begin{fundinginformation}
This work was carried out within the state assignment of the Central Astronomical Observatory at Pulkovo of the Russian Academy of Sciences.
\end{fundinginformation}

\begin{dataavailability}
The Joint Science Operations Center (\url{https://jsoc.stanford.edu}) provides the SDO/HMI data (\texttt{hmi.M\_720s}, \texttt{hmi.Ic\_720s}) and the SOHO/MDI magnetogram (\texttt{mdi.fd\_M\_\allowbreak96m\_lev182}). SOHO/MDI continuum observations are available through the SOHO archive at \url{https://soho.nascom.nasa.gov/data/}.
The \textit{Hinode}/\allowbreak SOT-SP Level-2 data are available through the Community Spectro-polarimetric Analysis Center at \url{https://doi.org/10.5065/D6JH3J8D}.
\end{dataavailability}

\begin{codeavailability}
The analysis code is available from the corresponding author on reasonable request.
\end{codeavailability}

\begin{ethics}
\par\noindent\textbf{Use of AI Tools.}
The authors used the AI to assist with language editing and manuscript preparation. The authors reviewed and edited all output and take full responsibility for the content of the publication.

\begin{conflict}
The authors declare no competing interests.
\end{conflict}
\end{ethics}

\end{document}